\documentclass[%
 reprint,
 amsmath,amssymb,
 aps,
prb,
]{revtex4-2}

\usepackage{graphicx}
\usepackage{dcolumn}
\usepackage{bm}
\usepackage[T1]{fontenc}
\usepackage[caption=false]{subfig}
\usepackage{xcolor}
\usepackage{mathtools}
\usepackage{amsmath}

\usepackage{siunitx}
\DeclareSIUnit\angstrom{\text{\AA}}

\usepackage{etoolbox}

\makeatletter
\patchcmd{\@bibdataout@aps}{author="08"}{author="48"}{}{}
\patchcmd{\@bibdataout@aps}{author="08"}{author="48"}{}{}
\makeatother

\begin{document}

\preprint{APS/123-QED}

\title{ Polarization-mediated attraction from quasiperiodic geometry }

\author{Hyeonsoo Song}
 \email{hyeonsoo1227@kaist.ac.kr}
 \altaffiliation[]{Department of Physics, Korea Advanced Institute of Science and Technology, Daejeon 34141, South Korea}
 \author{YouYoung Joung}
 \email{young_sl.physics@kaist.ac.kr}
\altaffiliation{%
Department of Physics, Korea Advanced Institute of Science and Technology, Daejeon 34141, South Korea}%
\author{SungBin Lee}%
 \email{sungbin@kaist.ac.kr}
\affiliation{%
Department of Physics, Korea Advanced Institute of Science and Technology, Daejeon 34141, South Korea
}%

\date{\today}

\begin{abstract}
We demonstrate that quasiperiodic geometry alone can generate attractive pairing interactions and stabilize superconductivity, without the unit-cell inhomogeneity required for polarization-mediated attraction in corresponding periodic lattices. Using a monatomic Ammann–Beenker (AB) quasicrystal with uniform hopping, we develop a self-consistent real-space semiclassical polarization model incorporating induced atomic dipoles and nonlinear valence-charge redistribution in response to localized test electrons. The quasiperiodic arrangement of atoms produces spatially varying polarization responses and overlaps between polarization clouds, giving rise to an inhomogeneous landscape of coexisting attractive and repulsive intersite interactions. Incorporating these emergent interactions into self-consistent real-space Bogoliubov–de Gennes (BdG) calculations, we find a spatially inhomogeneous superconducting state with site-dependent pairing amplitudes and local critical temperatures, while retaining global superconducting stiffness characterized by a finite superfluid weight. Our results establish quasiperiodic geometry as an intrinsic source of polarization-mediated attraction and demonstrate that superconductivity can emerge without additional atomic or hopping inhomogeneity.
\end{abstract}

\maketitle


\section{\label{sec:level1}Introduction}

The discovery of superconductivity in quasicrystals has opened new avenues for exploring electronic pairing in solids without translational symmetry. Bulk superconductivity was first established in the icosahedral Al--Zn--Mg quasicrystal with a transition temperature of approximately $0.05$~K~\cite{Kamiya2018QC}, followed by superconductivity near $1$~K in the van der Waals layered dodecagonal quasicrystal $\mathrm{Ta}_{1.6}\mathrm{Te}$~\cite{Tokumoto2024TaTe}. Measurements of its upper critical field and nuclear magnetic resonance have further revealed distinctive superconducting responses in $\mathrm{Ta}_{1.6}\mathrm{Te}$-based quasicrystals~\cite{Terashima2024TaTe,Matsudaira2026NMR}. Superconductivity has also been found in structurally related crystalline approximants, including Tsai-type Au--Ge--Yb and Au--Al--La compounds~\cite{Deguchi2015Tsai,Suzuki2026Tsai}, and in tunable Moir\'e quasicrystals formed from incommensurately twisted graphene layers~\cite{Uri2023Moire}. More broadly, superconducting misfit-layer compounds composed of mutually incommensurate crystalline subsystems provide complementary platforms for studying the interplay between structural incommensurability and electronic pairing~\cite{Nader1998Misfit,Sajilesh2025Misfit,Itahashi2025Misfit}. These developments motivate a microscopic understanding of how nonperiodic atomic arrangements influence superconductivity.

Unlike periodic crystals, quasicrystals possess long-range spatial order without translational symmetry. Consequently, conventional crystal momentum is not a good quantum number and standard Bloch-based descriptions of electronic states and momentum-space Cooper pairing cannot be directly applied. Their deterministic quasiperiodic order also distinguishes them from amorphous systems, for which disorder-averaged descriptions are often appropriate. The nonrepeating distribution of local atomic environments can strongly influence electronic wave functions, polarization, and pairing correlations. A real-space approach that explicitly resolves local geometric patterns is therefore particularly valuable.

Several theoretical approaches have investigated superconductivity in quasiperiodic lattices. Attractive Hubbard models treated within real-space dynamical mean-field theory and self-consistent Bogoliubov--de Gennes (BdG) methods reveal spatially inhomogeneous superconducting order and nontrivial Cooper-pair distributions~\cite{Sakai2017QC,Araujo2019QC,Takemori2020QC}. Real-space generalizations of the Kohn--Luttinger mechanism show that weak repulsive interactions may favor unconventional superconducting channels and associated exotic phases~\cite{Cao2020KL,Liu2024NematicQC}. Recent studies of graphene quasicrystals and dodecagonal lattices further elucidate the influence of quasiperiodic electronic states and local geometry on pairing patterns~\cite{Ghadimi2025Graphene,Jeon2025Pattern}. Nevertheless, the microscopic generation of locally attractive screened interactions directly from quasiperiodic geometry remains comparatively unexplored. In particular, these model studies commonly begin with spatially uniform bare interaction parameters.

One possible microscopic route to attraction involves electronic polarization and strong short-range screening of Coulomb repulsion. A real-space semiclassical framework incorporating induced atomic dipoles and bond-charge redistribution highlights the importance of local-field effects and nonlinear interference between overlapping polarization clouds in determining the screened interaction~\cite{Sawatzky2009Polarization,Berciu2009Polarons,Derriche2025Polarization}. The translationally repeated  environments of periodic lattices constrain these responses, whereas a quasiperiodic lattice presents a nonrepeating distribution of coordination geometries even when the constituent atoms and nearest-neighbor hopping amplitudes are uniform. This suggests that quasiperiodic geometry alone may generate spatially inhomogeneous screening and locally attractive interactions.

In this work, we demonstrate that quasiperiodic geometry alone can transform bare Coulomb repulsion into effective intersite attraction through electronic polarization, without the explicit unit-cell nonuniformity required in corresponding periodic lattice models. To isolate the role of geometry, we consider a monatomic Ammann–Beenker (AB) quasicrystal with uniform bond lengths and nearest-neighbor hopping. Using a self-consistent real-space semiclassical polarization model, we calculate induced atomic dipoles and nonlinear valence-charge redistribution induced by pairs of localized test electrons. The geometry-dependent overlap of polarization clouds gives rise to a spatially inhomogeneous network of coexisting attractive and repulsive short-range intersite interactions, while the on-site interactions remain repulsive. 
Incorporating these screened interactions into self-consistent real-space Bogoliubov--de Gennes (BdG) calculations, we find that the superconducting
order parameter closely follows the emergent attractive-bond network, producing locally varying pairing amplitudes and pairing-onset scales. This spatial correspondence shows that quasiperiodic geometry shapes not only the effective interactions but also the locations where pairing is favored and its local thermal stability. 
Despite this pronounced amplitude inhomogeneity, the superfluid weight remains finite. Within the BdG description, the fragmented pairing texture therefore retains a collective stiffness against long-wavelength phase twists, demonstrating that spatial fragmentation of the pairing amplitude is compatible with a system-wide superconducting response.
Our results identify quasiperiodic geometry as an intrinsic source of polarization-mediated attraction and establish a microscopic, nonphononic route to superconductivity without phenomenologically imposed attractive interactions.

\section{Site-dependent Interaction screened by polarization}
Attractive Hubbard models with spatially uniform on-site attraction describe how quasiperiodic geometry shapes superconducting order while treating the attraction itself as an input parameter~\cite{Sakai2017QC,Araujo2019QC,Takemori2020QC}. Here, we calculate spatially dependent intersite interactions from the polarization response of the quasiperiodic lattice. Building on polarization-based descriptions of short-range screening in iron pnictides and cuprates~\cite{Sawatzky2009Polarization,Berciu2009Polarons,Derriche2025Polarization}, we adopt a real-space semiclassical framework that self-consistently couples induced atomic dipoles to valence-charge redistribution, the latter accounting for bond polarization.

We consider a monatomic Ammann--Beenker (AB) quasicrystal constructed from squares and rhombi with a common edge length $a$. The tiling has eightfold rotational order and bulk coordination numbers ranging from $z=3$ to $z=8$. Our calculations use a finite patch of $N=2361$ sites, whose construction is described in Appendix~A. To isolate the role of geometry, all atomic positions are fixed, and all sites share the same reference valence $n_v$, atomic polarizability $\alpha$, and atomic-energy prescription. Hopping occurs along tiling edges with a uniform amplitude $t_v$. We consider a time-reversal-symmetric, spin-independent screening problem and neglect spin--orbit coupling, suppressing the spin index below. For a fixed configuration of test electrons, the valence-charge response is described by
\begin{equation}
H_v
=
-t_v\sum_{\langle i,j\rangle}
\left(v_i^\dagger v_j+\mathrm{h.c.}\right)
+\sum_{i=1}^{N}\epsilon_i v_i^\dagger v_i,
\label{eq:screening-Hv}
\end{equation}
where $v_i^\dagger$ ($v_i$) creates (annihilates) a valence electron at site $i$, $\langle i,j\rangle$ denotes a tiling edge, and $\epsilon_i$ is determined self-consistently by the electrostatic and atomic-charging contributions.

For test electrons on distinct sites, their positions are specified by $n_i^{\mathrm{test}}\in\{0, 1\}$. The background response is parameterized by the atomic dipole moments $\mathbf P_i$ and the dimensionless net site charges
\begin{equation}
Q_i=n_v(1-\rho_i),
\qquad
\sum_{i=1}^{N}\rho_i=N.
\label{eq:screening-charge}
\end{equation}
Here, $eQ_i$ is the background charge excluding the test electrons, with $e>0$ the elementary charge; the positive ionic and redistributed valence charges are $en_v$ and $-en_v\rho_i$, respectively. The normalization ensures $\sum_iQ_i=0$, although the background need not be locally neutral. Including the test electrons, the total charge is $-e\sum_i n_i^{\mathrm{test}}$.

The dipoles respond to the local electric field according to
\begin{equation}
\mathbf P_i
=
\alpha\left(
\mathbf E_{Q,i}
+\mathbf E_{e,i}
+\mathbf E_{P,i}
\right),
\label{eq:screening-dipole}
\end{equation}
where the three fields arise from the background charges, test electrons, and other induced dipoles. Defining $\mathbf r_{ij}=\mathbf r_i-\mathbf r_j$ and $r_{ij}=|\mathbf r_{ij}|$, we have
\begin{align}
\mathbf E_{Q,i}
&=ke\sum_{j\ne i}\frac{Q_j\mathbf r_{ij}}{r_{ij}^{3}},
\nonumber\\
\mathbf E_{e,i}
&=-ke\sum_{j\ne i}\frac{n_j^{\mathrm{test}}\mathbf r_{ij}}{r_{ij}^{3}},
\nonumber\\
\mathbf E_{P,i}
&=k\sum_{j\ne i}
\left[
\frac{3(\mathbf P_j\cdot\mathbf r_{ij})\mathbf r_{ij}}{r_{ij}^{5}}
-\frac{\mathbf P_j}{r_{ij}^{3}}
\right],
\label{eq:screening-fields}
\end{align}
with Coulomb constant $k=14.40\,\mathrm{eV}\,\cdot\text{\AA}/e^2$. The corresponding potentials are
\begin{align}
V_{Q,i}&=ke\sum_{j\ne i}\frac{Q_j}{r_{ij}},
\nonumber\\
V_{e,i}&=-ke\sum_{j\ne i}\frac{n_j^{\mathrm{test}}}{r_{ij}},
\nonumber\\
V_{P,i}&=k\sum_{j\ne i}\frac{\mathbf P_j\cdot\mathbf r_{ij}}{r_{ij}^{3}},
\label{eq:screening-potentials}
\end{align}
which enter the on-site energy as
\begin{equation}
\epsilon_i
=
-e\left(V_{Q,i}+V_{e,i}+V_{P,i}\right)+A_i.
\label{eq:screening-onsite}
\end{equation}

The local electron-addition energy $A_i$ depends on the charge state including the test electrons,
\begin{equation}
q_i\equiv Q_i^{\mathrm{net}}=Q_i-n_i^{\mathrm{test}}.
\end{equation}
Using the atomic-energy convention of the model, we define
\begin{equation}
I(m)=
\begin{cases}
E_A(|m|+1), & m\le 0,\\
-E_I(m), & m>0,
\end{cases}
\label{eq:screening-atomic-input}
\end{equation}
where $E_A(m)$ and $E_I(m)$ are the electron-affinity and ionization-energy inputs. For a noninteger charge state, let $m_i=\lfloor q_i\rfloor$ and $f_i=q_i-m_i$, with $0\le f_i<1$. Linear interpolation gives
\begin{equation}
A_i=(1-f_i)I(m_i)+f_iI(m_i+1).
\label{eq:screening-atomic-interpolation}
\end{equation}

Within the semiclassical valence-density ansatz, we parameterize $\rho_i$ using the lowest-eigenvalue eigenvector $\mathbf u$ of the one-particle Hamiltonian associated with $H_v$:
\begin{equation}
\rho_i=|u_i|^2,
\qquad
\sum_{i=1}^{N}|u_i|^2=N.
\label{eq:screening-density-update}
\end{equation}
For each test-electron configuration, we iteratively update the valence charges, induced dipoles, atomic energies, and electrostatic potentials until self-consistency is reached.

We use an energy-gain convention for the polarization functional: positive $E_{\mathrm{pol}}$ represents a lowering of the polarization and atomic-charging energy. For a configuration containing test electrons $e_1,\ldots,e_n$,
\begin{equation}
\begin{aligned}
E_{\mathrm{pol}}^{e_1,\ldots,e_n}
=
\sum_{i=1}^{N}\Bigg[
&\frac{1}{2}\mathbf P_i\cdot
\left(\mathbf E_{Q,i}+\mathbf E_{e,i}\right)\\
&-eQ_i\left(\frac{1}{2}V_{Q,i}+V_{e,i}\right)
-\Omega_i
\Bigg].
\end{aligned}
\label{eq:Epol}
\end{equation}
All quantities are evaluated in the corresponding self-consistent state. The cumulative local atomic-charging contribution $\Omega_i$ is constructed from $I(m)$; its prescription and the numerical atomic inputs are given in Appendix~B.

For two test electrons at distinct sites $i$ and $j$, the pair screening energy is
\begin{equation}
E_{\mathrm{screen}}(\mathbf r_i,\mathbf r_j)
=
E_{\mathrm{pol}}^{e_i,e_j}
-E_{\mathrm{pol}}^{e_i}
-E_{\mathrm{pol}}^{e_j}
+E_{\mathrm{pol}}^{0},
\label{eq:screen}
\end{equation}
where $E_{\mathrm{pol}}^{0}$ is the unperturbed background contribution. This subtraction isolates the nonadditive energy gain of the combined response. The effective intersite interaction is
\begin{equation}
V_{ij}^{\mathrm{eff}}
=
\frac{ke^2}{r_{ij}}
-E_{\mathrm{screen}}(\mathbf r_i,\mathbf r_j),
\qquad i\ne j.
\label{eq:screening-effective}
\end{equation}
Net attraction occurs when $E_{\mathrm{screen}}>ke^2/r_{ij}$. On-site interactions,  $V_{ii}^{\mathrm{eff}}$, require a separate local charging prescription for two test electrons at the same site (See Appendix~C.).

\begin{figure*}[htb!]
    \centering
    \setlength{\tabcolsep}{0pt}
    \renewcommand{\arraystretch}{0}
    \captionsetup[subfloat]{labelfont={large,bf}}

    \begin{tabular}{@{}c@{\hspace{0.03\textwidth}}c@{}}
        \subfloat[]{%
            \includegraphics[width=0.47\textwidth]{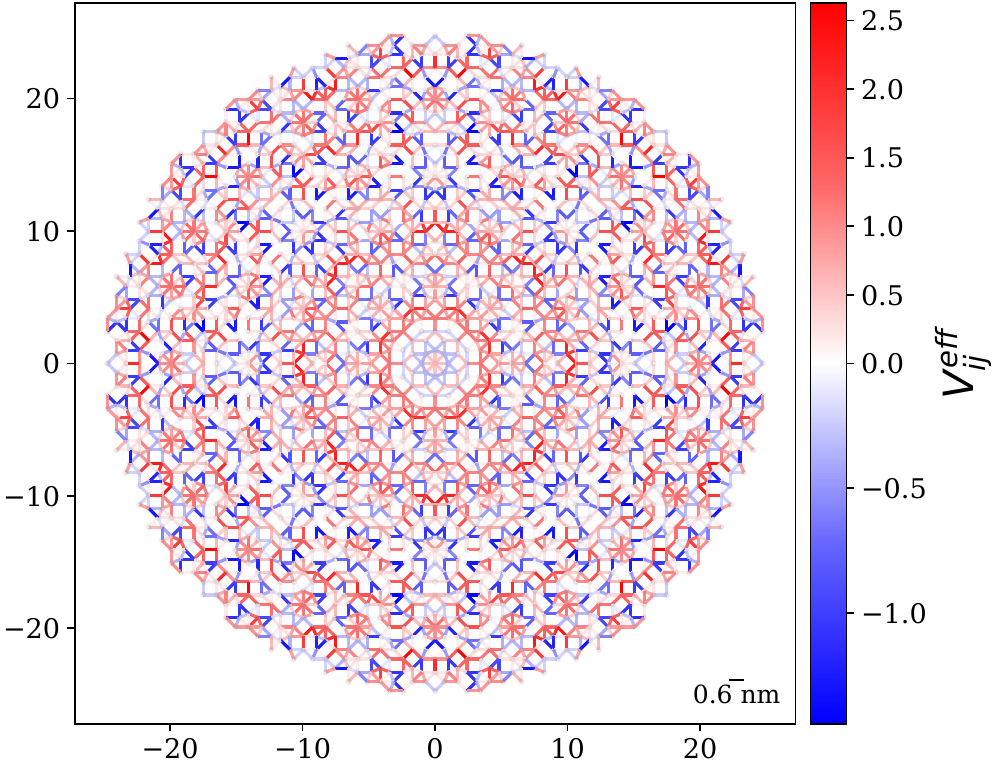}%
            \label{fig:sub-first}%
        }%
        &
        \subfloat[]{%
            \includegraphics[width=0.515\textwidth]{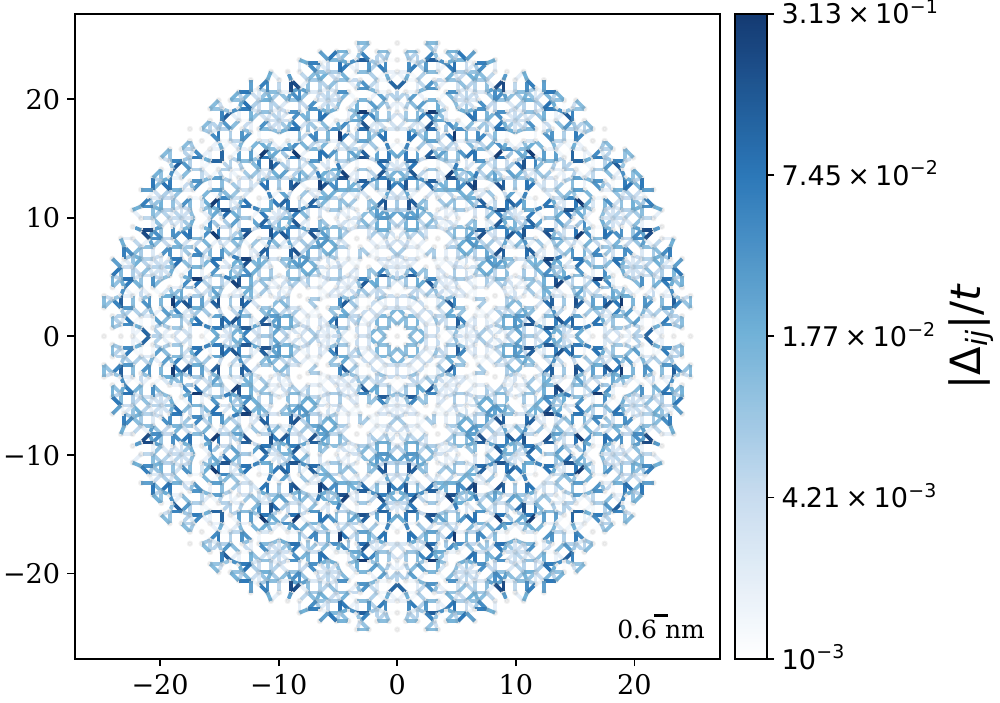}%
            \label{fig:sub-second}%
        }%
        \\
        \subfloat[]{%
            \includegraphics[width=0.46\textwidth]{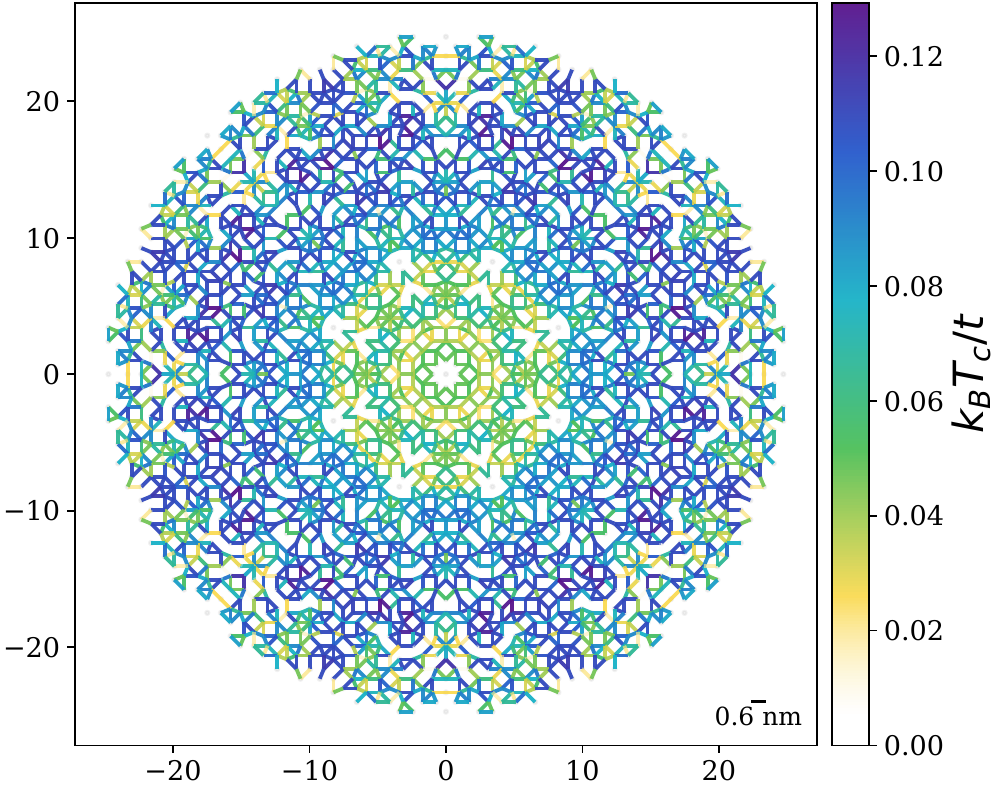}%
            \label{fig:sub-third}%
        }%
        &
        \subfloat[]{%
            \includegraphics[width=0.45\textwidth]{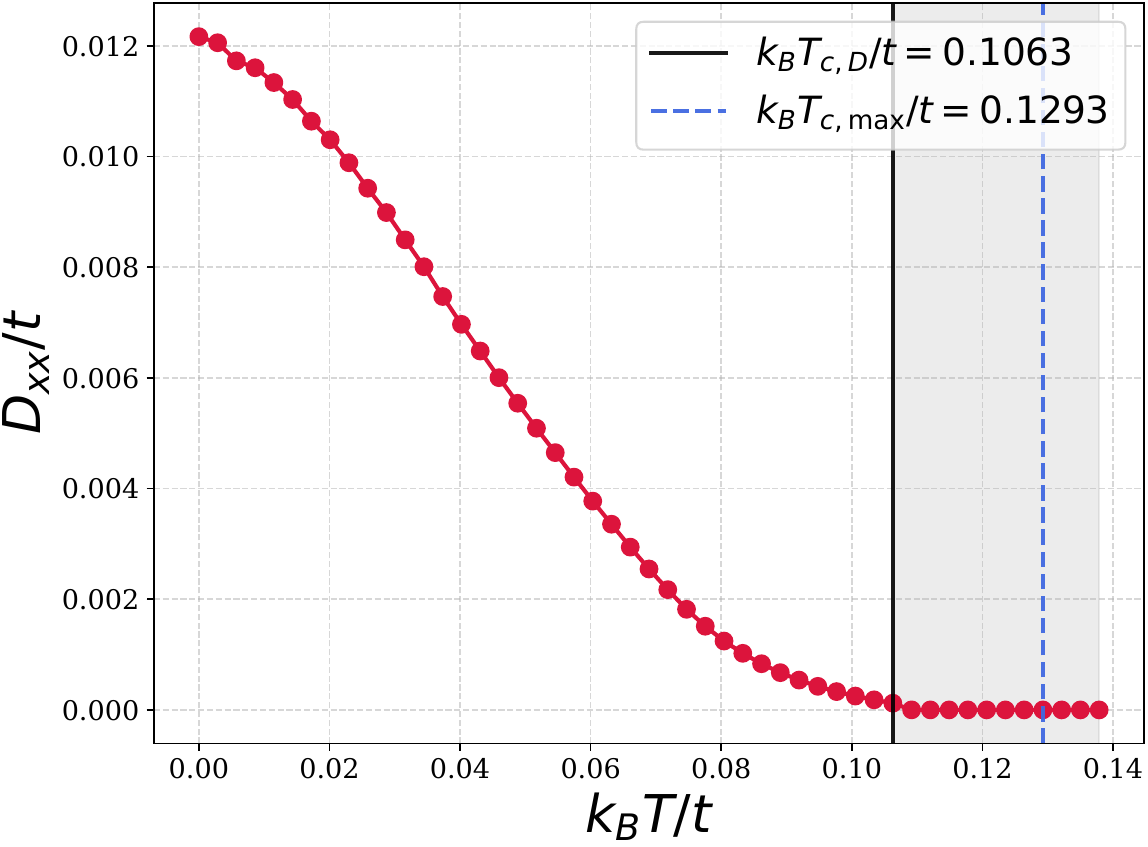}%
            \label{fig:sub-fourth}%
        }%
    \end{tabular}

    \caption{
    (a) Effective intersite interactions $V_{ij}^{\mathrm{eff}}$ ($i\ne j$), in eV, on an AB patch with $N=2361$ sites. The screening calculation uses $n_v=1$, $t_v=3.0\,\mathrm{eV}$, and oxygen atomic parameters at every site. The physical tiling edge length is $0.6\,\mathrm{nm}$, represented by unity in the plot.
    (b) Pairing order parameter $\Delta_{ij}/t$ at zero temperature and filling $\nu\approx1/2$.
    (c) Local pairing-onset temperatures $k_BT_c/t$ associated with $\Delta_{ij}$.
    (d) Superfluid weight $D_{xx}/t$ as a function of $k_BT/t$. Here, $T_{c,D}$ is the temperature at which $D_{xx}$ vanishes, and $T_{c,\max}$ is the maximum local pairing-onset temperature. The hopping $t$ sets the energy scale of the superconducting model introduced below.
    }
    \label{fig:interaction}
\end{figure*}

For the subsequent pairing calculations, we make a short-range approximation by retaining the intersite interactions in
\begin{equation}
S_{\mathrm{inter}}
=
\left\{(i,j)\,\middle|\,0<r_{ij}\le a\right\},
\label{eq:screening-pair-set}
\end{equation}
with $a=1$ in lattice units. This set includes both tiling edges and nearby pairs not directly connected by an edge, and therefore differs from the hopping adjacency in Eq.~\eqref{eq:screening-Hv}. For the parameters and finite patch studied here, all numerically identified attractive intersite interactions lie within $S_{\mathrm{inter}}$. Some more distant pairs exhibit appreciable screening, occasionally exceeding that of pairs within this set, but their net interactions remain repulsive.

Figure~\ref{fig:interaction}(a) shows a strongly inhomogeneous distribution of attractive ($V_{ij}^{\mathrm{eff}}<0$) and repulsive ($V_{ij}^{\mathrm{eff}}>0$) interactions. The attractive interactions have comparable magnitudes to the repulsive ones and occur throughout the lattice, providing spatially distributed pairing channels. The on-site interactions and unperturbed background on-site energies are shown in Appendix (Figs.~\ref{fig:appendix}(a) and \ref{fig:appendix}(b), respectively).

In this parameter regime, screening is dominated by valence-charge redistribution, while induced atomic dipoles provide a smaller contribution. The test electrons favor depletion of nearby valence charge, producing positive changes in the background charge. In Eq.~\eqref{eq:Epol}, a positive $Q_i$ contributes favorably through the charge--test-electron term $-eQ_iV_{e,i}$. The interactions among redistributed charges and the charge-state-dependent contribution $\Omega_i$ also enter the energy balance, making the screening sensitive to the self-consistent valence-density profile.

Highly coordinated sites tend to exhibit weaker screening and predominantly repulsive interactions with their neighbors. Their enhanced background valence densities modify the local atomic-charging response and can limit further redistribution when the screening clouds overlap. Coordination number alone, however, is insufficient to determine the interaction: equally coordinated sites can have different interaction profiles because their surrounding environments differ. The screening landscape thus reflects the broader quasiperiodic geometry as well as the immediate connectivity of each site.

The present model demonstrates that quasiperiodic geometry can generate spatially inhomogeneous interactions with local attraction, even with uniform atomic inputs and hopping amplitudes. The distinct environments of the AB tiling modulate valence-charge redistribution and screening, linking the spatial structure of the effective interaction directly to the lattice geometry. These interactions provide the microscopic input for the superconducting calculations that follow.


\section{Extended Hubbard model and spin-singlet pairing}

We now examine the pairing states supported by the geometry-dependent interactions obtained in the previous section. We use these interactions as fixed couplings in an effective extended Hubbard model, retaining the intersite interaction in the spin-singlet channel. The mobile carriers are described by the operators $c_{i\sigma}$ and $c_{i\sigma}^{\dagger}$, with $n_{i\sigma}=c_{i\sigma}^{\dagger}c_{i\sigma}$ and $n_i=n_{i\uparrow}+n_{i\downarrow}$. The effective Hamiltonian is
\begin{align}
H^{\mathrm{eff}}
={}&-t\sum_{\langle i,j\rangle,\sigma}
\left(c_{i\sigma}^{\dagger}c_{j\sigma}+\mathrm{h.c.}\right)
\nonumber\\
&+\sum_{i,\sigma}(\epsilon_i^{(0)}-\mu)n_{i\sigma}
+\sum_i U_i
\left(n_{i\uparrow}-\frac12\right)
\left(n_{i\downarrow}-\frac12\right)
\nonumber\\
&-\frac14 \sum_{(i,j)\in S_{\mathrm{inter}}}V_{ij}
\bigl(
c_{i\uparrow}^{\dagger}c_{j\downarrow}^{\dagger}
-c_{i\downarrow}^{\dagger}c_{j\uparrow}^{\dagger}
\bigr)
\nonumber\\
&\quad\times
\bigl(
c_{j\downarrow}c_{i\uparrow}
-c_{j\uparrow}c_{i\downarrow}
\bigr).
\label{eq:extended-Hubbard}
\end{align}
The prefactor $1/4$ accounts for the singlet normalization and the two orientations of each pair in $S_{\mathrm{inter}}$. Here, $\epsilon_i^{(0)}$ is the self-consistent background on-site energy, and $\mu$ controls the carrier filling. The hopping $t$ characterizes the mobile carriers and need not equal the valence-electron hopping $t_v$ used in the screening calculation.
 The interaction parameters are
\begin{equation}
U_i=V_{ii}^{\mathrm{eff}},
\qquad
V_{ij}=
\begin{cases}
-V_{ij}^{\mathrm{eff}}, &(i,j)\in S_{\mathrm{inter}},\\
0, &\text{otherwise}.
\end{cases}
\label{eq:pairing-couplings}
\end{equation}
Thus, $V_{ij}>0$ denotes an attractive singlet channel. The set $S_{\mathrm{inter}}$ is the short-range interaction set defined in Eq.~\eqref{eq:screening-pair-set}.

We restrict the mean-field calculation to nonmagnetic, spin-balanced solutions,
$\langle n_{i\uparrow}\rangle=\langle n_{i\downarrow}\rangle=\langle n_i\rangle/2$.
We retain the on-site and intersite Hartree terms and the intersite singlet anomalous terms, while neglecting normal Fock and on-site anomalous contributions. The bond pair potential is
\begin{equation}
\Delta_{ij}=V_{ij}F_{ij},
\qquad
F_{ij}
=
\frac12\left(
\langle c_{i\uparrow}c_{j\downarrow}\rangle
-\langle c_{i\downarrow}c_{j\uparrow}\rangle
\right),
\label{eq:singlet-gap-definition}
\end{equation}
with $\Delta_{ij}=\Delta_{ji}$. The Hartree terms give the local effective chemical potential
\begin{equation}
\mu_i
=
\mu+\frac{U_i}{2}
-\frac{U_i}{2}\langle n_i\rangle
+\frac14\sum_j V_{ij}\langle n_j\rangle.
\label{eq:Hartree-chemical-potential}
\end{equation}
Up to an additive constant, the resulting mean-field Hamiltonian is
\begin{align}
H_{\mathrm{MF}}^{\mathrm{eff}}
=\sum_{i,j,\sigma}
h_{ij}c_{i\sigma}^{\dagger}c_{j\sigma}
\!+\!\sum_{(i,j)\in S_{\mathrm{inter}}}
\left(
\Delta_{ij}c_{i\uparrow}^{\dagger}c_{j\downarrow}^{\dagger}
+\mathrm{h.c.}
\right),
\label{eq:pairing-mean-field}
\end{align}
where
\begin{equation}
h_{ij}
\!=\!
-t_{ij}+(\epsilon_i^{(0)}-\mu_i)\delta_{ij},
\quad
t_{ij}
=
\begin{cases}
t, &\langle i,j\rangle\text{ is a tiling edge}\\
0, &\text{otherwise}.
\end{cases}
\label{eq:normal-state-matrix}
\end{equation}

In the spin-reduced Nambu basis $(c_{\uparrow},c_{\downarrow}^{\dagger})$, the Bogoliubov--de Gennes (BdG) equations take the form
\begin{equation}
\sum_j
\begin{pmatrix}
h_{ij} & \Delta_{ij}\\
\Delta_{ji}^{*} & -h_{ij}^{*}
\end{pmatrix}
\begin{pmatrix}
u_j^n\\
v_j^n
\end{pmatrix}
=
E_n
\begin{pmatrix}
u_i^n\\
v_i^n
\end{pmatrix}.
\label{eq:BdG-eigenproblem}
\end{equation}
The spectrum contains particle--hole-related eigenvalues $\pm E_n$. Throughout the following self-consistency equations, $n$ runs over all $2N$ eigenstates of this BdG matrix, including both positive and negative energies:
\begin{align}
\langle n_i\rangle
&=
2\sum_{n=1}^{2N}|u_i^n|^2f(E_n),
\label{eq:BdG-density}\\
\Delta_{ij}
&=
\frac{V_{ij}}4
\sum_{n=1}^{2N}
\left(
u_i^n v_j^{n*}
+u_j^n v_i^{n*}
\right)
\tanh\!\left(\frac{E_n}{2k_BT}\right).
\label{eq:BdG-gap}
\end{align}
Here, $f(E)=[\exp(E/k_BT)+1]^{-1}$ is the Fermi--Dirac function. These equations are solved together with Eq.~\eqref{eq:Hartree-chemical-potential} at each temperature.

Figure~\ref{fig:interaction}(b) shows the spatial distribution of the self-consistent intersite spin-singlet pair potential $\Delta_{ij}$, defined in Eq.~\eqref{eq:singlet-gap-definition}, at zero temperature and filling $\nu\approx1/2$. We set $t=0.6\,\mathrm{eV}$, for which the average attractive coupling
\begin{equation}
\bar V
=
\frac{1}{N_a}
\sum_{\substack{(i,j)\in S_{\mathrm{inter}}\\i<j,\;V_{ij}>0}}
V_{ij},
\label{eq:average-attraction}
\end{equation}
satisfies $\bar V/t\approx1$; $N_a$ is the number of attractive site pairs, each counted once. The resulting $\Delta_{ij}$ varies strongly among site pairs and closely follows the attractive-interaction pattern in Fig.~\ref{fig:interaction}(a). This spatial structure also reflects the coupling between different pairing environments through electronic hopping, as captured by the self-consistent BdG equations.
 Fig.~\ref{fig:interaction}(b) illustrates the spatially inhomogeneous pairing supported by the geometry-dependent interactions.
Figure~\ref{fig:interaction}(c) summarizes the bond-dependent pairing-onset scales $T_{c,ij}$ extracted from the temperature evolution of the order parameters. These scales characterize the nonuniform development of local pairing amplitudes. Because the gap equations couple the bonds through electronic propagation, their spatial variation alone does not establish independent thermodynamic transitions on individual bonds.

To characterize the collective current response of the spatially inhomogeneous paired state, we evaluate the static response along the $x$ direction using the real-space Kubo formula,
\begin{equation}
D_{xx}
=
\frac{1}{N}
\left[
\langle \hat K_{xx}\rangle_{\mathrm{MF}}
-
\int_0^\beta d\tau\,
\langle \delta\hat J_x(\tau)\delta\hat J_x(0)\rangle_{\mathrm{MF}}
\right],
\label{eq:mean-field-current-response}
\end{equation}
where $\hat K_{xx}$ and $\hat J_x$ are the diamagnetic and current operators, respectively, $\delta\hat J_x=\hat J_x-\langle\hat J_x\rangle_{\mathrm{MF}}$, and $\beta=(k_BT)^{-1}$. We set $\hbar = 1$. The two terms give the diamagnetic and paramagnetic contributions to the response. The expectation values are evaluated in the self-consistent BdG state with the mean-field potentials held fixed. We report $D_{xx}/t$ using the normalization specified in Appendix~D.

Figure~\ref{fig:interaction}(d) shows the temperature dependence of $D_{xx}/t$ at filling $\nu\approx1/2$. At low temperature, the strongly modulated pair potential coexists with a finite current response. Upon heating, $D_{xx}$ vanishes at $T_{c,D}<T_{c,\max}$, while local pairing amplitudes remain finite on some site pairs. This separation highlights the distinction between local pairing and the response of the paired state as a whole. Whereas $\Delta_{ij}$ describes pairing on an individual site pair, $D_{xx}$ depends on current correlations throughout the BdG state, in which electronic hopping couples the different local pairing environments. The collective response therefore reflects both the local pairing amplitudes and their spatial coupling across the lattice.

These results connect geometry-dependent screening to a spatially structured paired state with a finite low-temperature current response. The AB geometry generates an inhomogeneous interaction landscape whose pairing amplitudes evolve nonuniformly with temperature, producing distinct scales for the persistence of local pairing and the collective current response. Quasiperiodic order thus provides a microscopic route to inhomogeneous singlet pairing and its electrodynamic response without introducing random microscopic parameters.

\section{Conclusion}

We have identified an electronic mechanism that links quasiperiodic geometry to spatially selective intersite attraction. Using a real-space semiclassical polarization model on a monatomic Ammann--Beenker lattice with uniform hopping along equal-length tiling edges, we find that valence-charge redistribution overscreens the bare Coulomb repulsion for selected short-range site pairs. The resulting coexistence of attractive and repulsive interactions reflects the different polarization environments generated by the tiling. Variations among equally coordinated sites further demonstrate that screening depends on the surrounding geometric arrangement beyond local coordination alone. Because the atomic positions remain fixed, the attractive channel arises entirely from electronic polarization within the model, providing a non-phononic origin for the pairing interaction.

Using these screened interactions in self-consistent Bogoliubov--de Gennes calculations, we obtain a strongly modulated intersite spin-singlet pair potential whose spatial distribution closely follows the attractive-interaction pattern. Electronic hopping couples the different local pairing environments, and the resulting state exhibits a finite low-temperature current response. Upon heating, this response vanishes while some site pairs retain finite pairing amplitudes, revealing distinct temperature scales for local pairing and the response of the full BdG state. The spatially selective attraction therefore supports a paired state whose thermal evolution involves both the variation of local amplitudes and their coupling across the lattice. These results connect the interaction landscape obtained from screening to observable properties of the resulting mean-field state.

The principal significance of this work is that the pairing interaction and its spatial consequences are traced to a common microscopic source. The effective couplings are obtained self-consistently from the electronic response of a lattice with uniform atomic inputs, so the inhomogeneity of pairing has an intrinsic geometrical basis. Quasiperiodic structure enters the superconducting problem through the formation of the attractive interaction itself and remains evident in the organization of the paired state. This establishes a direct link between charge redistribution, spatially varying interactions, and collective current response without introducing chemical disorder or random couplings. It identifies ordered aperiodic geometry as an active ingredient in electronically mediated pairing.

The geometry-dependent screening mechanism identified here provides a microscopic foundation for experimentally testable predictions of superconductivity in quasicrystals. Combining experimentally determined atomic structures with material-specific electronic parameters would allow its spatial and thermal consequences to be compared quantitatively with measurements. Spatially resolved tunneling spectroscopy, analyzed alongside atomic structure maps and calculated local densities of states, could test the predicted correlations between geometric environments and pairing signatures. 
Complementary measurements of the penetration depth or kinetic inductance could probe the temperature dependence of the superfluid stiffness, enabling a comparison between local superconducting spectra and the collective response of the paired state.

\begin{acknowledgments}
The authors thank George Sawatzky for inspiring discussions. This work was supported by the National Research Foundation of Korea (NRF) under Grant Nos. RS-2026-25475824 and RS-2023-00281839, and by the Air Force Office of Scientific Research under Award No. FA23862514054.

\end{acknowledgments}
\setcounter{figure}{0}
\renewcommand{\thefigure}{\Alph{figure}}

\appendix

\section{Construction of the Ammann--Beenker Quasicrystal}
\label{app:ab_construction}

We construct the Ammann--Beenker quasicrystal using the
cut-and-project method \cite{Socolar1989AB}. Starting from the four-dimensional
hypercubic lattice $\mathbb{Z}^{4}$, we associate each lattice
point $\mathbf{n}=a(n_1,n_2,n_3,n_4)^{\mathsf T}$ (where $a$ is the unit length) with its
images in a two-dimensional physical space and a complementary
two-dimensional perpendicular space:
\begin{equation}
    \mathbf{r}(\mathbf{n})=M\mathbf{n},
    \qquad
    \mathbf{r}^{\perp}(\mathbf{n})=M^{\perp}\mathbf{n}.
    \label{eq:ab_projection}
\end{equation}
The projection matrices are
\begin{equation}
    \begin{aligned}
        M &=
        \begin{pmatrix}
            1 & 1/\sqrt{2} & 0 & -1/\sqrt{2}\\
            0 & 1/\sqrt{2} & 1 &  1/\sqrt{2}
        \end{pmatrix},\\[6pt]
        M^{\perp} &=
        \begin{pmatrix}
            1 & -1/\sqrt{2} &  0 & 1/\sqrt{2}\\
            0 &  1/\sqrt{2} & -1 & 1/\sqrt{2}
        \end{pmatrix}.
    \end{aligned}
    \label{eq:ab_matrices}
\end{equation}
They satisfy $M(M^{\perp})^{\mathsf T}=0$ and
$MM^{\mathsf T}=M^{\perp}(M^{\perp})^{\mathsf T}=2I_2$,
where $I_2$ is the two-dimensional identity matrix. The physical and perpendicular subspaces are
mutually orthogonal in the four-dimensional
embedding space. We use this normalization so that the projections of the
four-dimensional unit basis vectors have unit length $a$ in
physical space. All lengths below are expressed in units of
this projected edge length. 

To select a discrete quasiperiodic set from the projected
lattice, we introduce an acceptance window $K$ in perpendicular
space. We choose $K$ to be the region enclosed by a regular
octagon centered at the origin. Its eight vertices, listed
counterclockwise, are
\begin{equation}
\begin{aligned}
    \mathbf{w}_1 &= \frac{1}{2}(\lambda,1), &
    \mathbf{w}_2 &= \frac{1}{2}(1,\lambda), \\
    \mathbf{w}_3 &= \frac{1}{2}(-1,\lambda), &
    \mathbf{w}_4 &= \frac{1}{2}(-\lambda,1), \\
    \mathbf{w}_5 &= \frac{1}{2}(-\lambda,-1), &
    \mathbf{w}_6 &= \frac{1}{2}(-1,-\lambda), \\
    \mathbf{w}_7 &= \frac{1}{2}(1,-\lambda), &
    \mathbf{w}_8 &= \frac{1}{2}(\lambda,-1),
\end{aligned}
\qquad \lambda/a=1+\sqrt{2}.
\label{eq:ab_window}
\end{equation}
Connecting consecutive vertices and closing the polygon
by joining $\mathbf{w}_8$ to $\mathbf{w}_1$ defines the
boundary of $K$. We define $K$ as the interior of the octagon
specified by these vertices, excluding its boundary.
Only hypercubic lattice points whose perpendicular-space
images lie inside this octagon are retained. The resulting
Ammann--Beenker lattice set $\mathcal{Q}_{\mathrm{AB}}$ is therefore
\begin{equation}
    \mathcal{Q}_{\mathrm{AB}}
    =
    \left\{
        M\mathbf{n}\;\middle|\;
        \mathbf{n}\in\mathbb{Z}^{4},\
        M^{\perp}\mathbf{n}\in K
    \right\}.
    \label{eq:ab_vertex_set}
\end{equation}
This construction produces an aperiodic tiling
with eightfold rotational and reflection symmetries,
corresponding to the dihedral group $D_8$.

For numerical calculations, we retain a finite circular patch
centered at the origin:
\begin{equation}
    \mathcal{Q}_{R}
    =
    \left\{
        M\mathbf{n}\in\mathcal{Q}_{\mathrm{AB}}
        \;\middle|\;
        |M\mathbf{n}|\leq R
    \right\}.
    \label{eq:ab_finite_patch}
\end{equation}
We label the retained vertices by site indices $i=1,\ldots,N$, with positions $\mathbf r_i=(x_i,y_i)=M\mathbf n_i$.
Here, two retained vertices $i$ and $j$ are connected by a
tiling edge if their parent hypercubic coordinates differ by
one unit basis vector:
\begin{equation}
    \mathbf{n}_j-\mathbf{n}_i=\pm\mathbf{e}_{\mu}
    \quad\text{for some }\mu\in\{1,2,3,4\}
    \label{eq:ab_edges}
\end{equation}
Here, $\mathbf{e}_{\mu}$ is the $\mu$th unit basis vector of
$\mathbb{Z}^{4}$. Since $|M\mathbf{e}_{\mu}|=a$ for all
$\mu\in\{1,2,3,4\}$, every tiling edge has unit
length and is oriented along one of the four
directions $0$, $\pi/4$, $\pi/2$, and $3\pi/4$,
modulo $\pi$.
These edges define the square and $45^\circ$ rhombic tiles
of the Ammann--Beenker tiling. To construct the physical lattice, we set $a=0.6\text{nm,}$ as both the four-dimensional hypercubic lattice constant and the edge length of the AB lattice tiles. This choice is based on the higher-dimensional lattice constants of experimentally observed quasicrystalline superconductors, such as $\mathrm{Al}$–$\mathrm{Zn}$–$\mathrm{Mg}$  \cite{Kamiya2018QC} and $\mathrm{Ta}_{1.6}\mathrm{Te}$ \cite{Tokumoto2024TaTe}, which range from a few angstroms to a few nanometers. Although these materials belong to different quasicrystalline classes than the AB tiling, this choice sets a physically realistic structural length scale for modeling superconducting quasicrystals. Moreover, we set the cutoff of radius $R=25a$ for the physical lattice projected from the hypercubic space with open boundary conditions, which corresponds to the $N=2361$ lattice sites in the main text. 

\begin{figure*}[htb!]
    \centering
    \subfloat[]{%
        \includegraphics[width=0.33\textwidth]{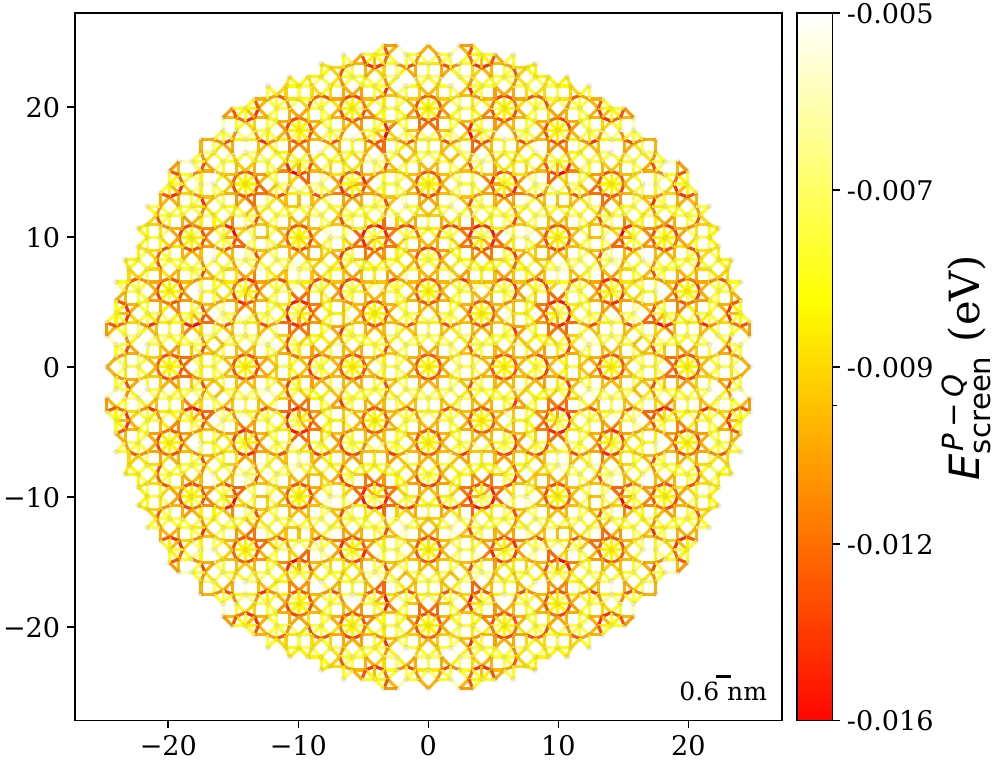}%
    }%
    \subfloat[]{%
        \includegraphics[width=0.33\textwidth]{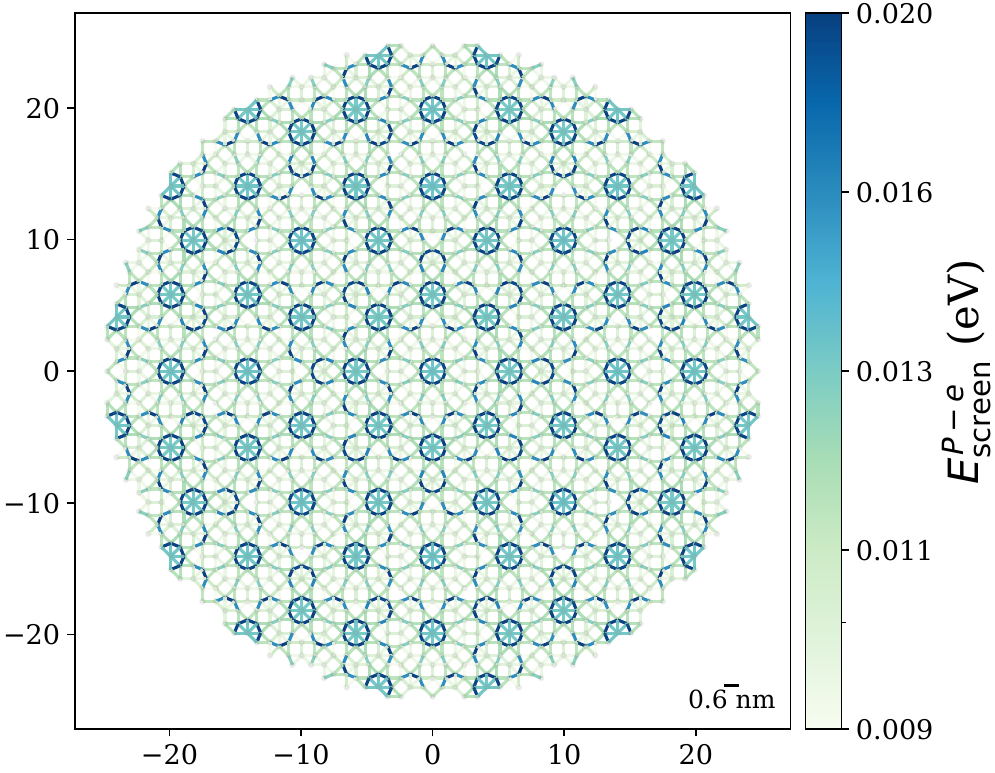}%
    }%
    \subfloat[]{%
        \includegraphics[width=0.33\textwidth]{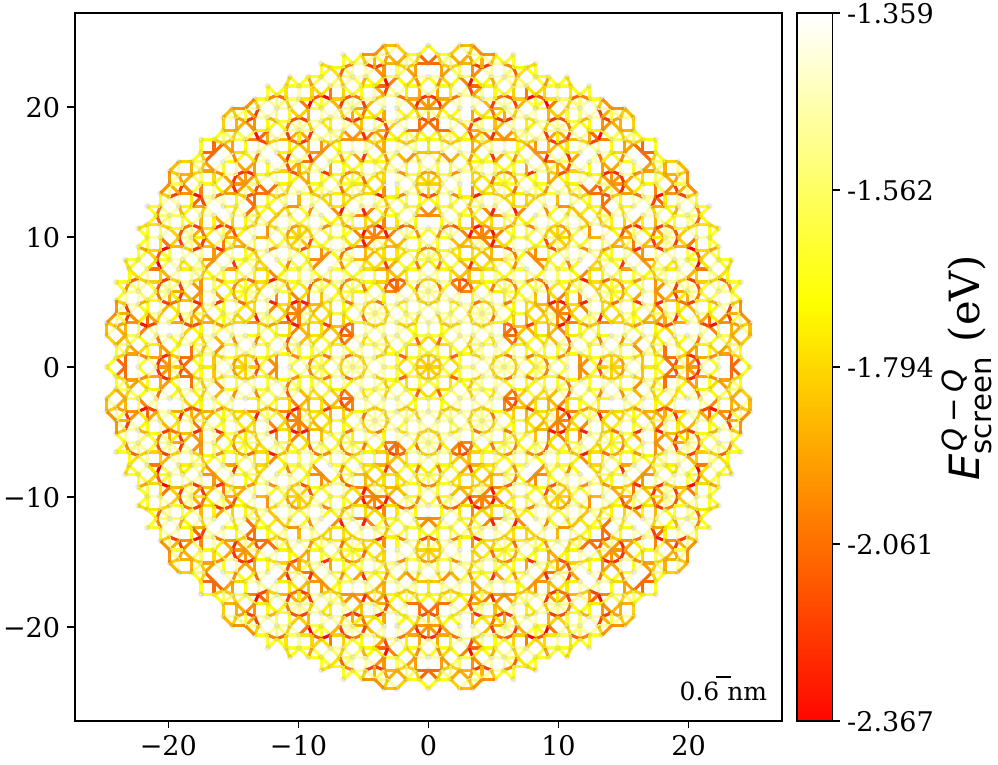}%
    }\par
    \subfloat[]{%
        \includegraphics[width=0.48\textwidth]{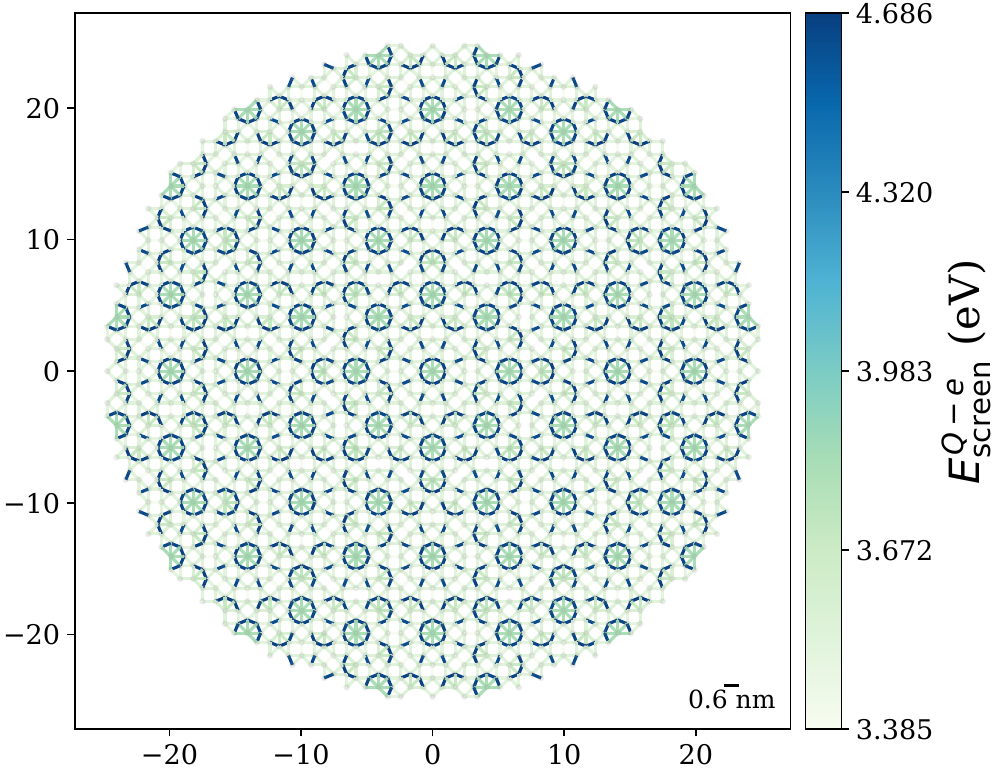}%
    }%
    \hspace{0.02\textwidth}%
    \subfloat[]{%
        \includegraphics[width=0.48\textwidth]{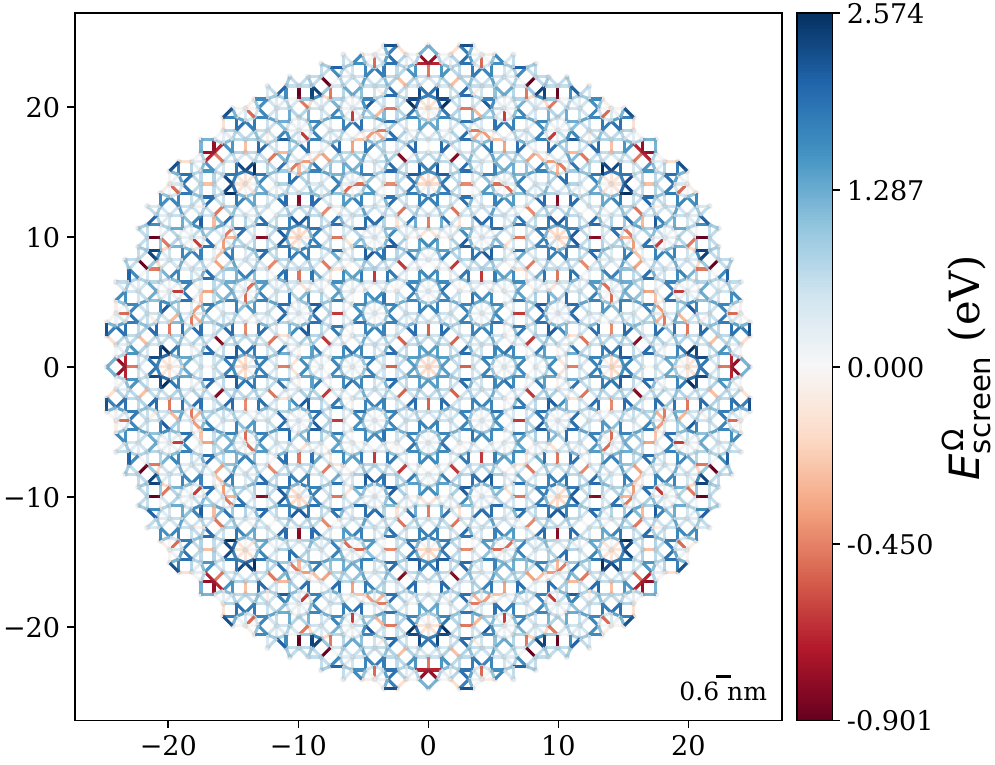}%
    }
    \caption{Contributions of the individual terms of $E_{\mathrm{screen}}(\vec{r}_{i}, \vec{r}_{j})$ distributed over lattice edges, where each stands for the contribution from coupling between (a) polarization and charge $E_{\mathrm{screen}}^{P-Q}$, (b) polarization and test electrons $E_{\mathrm{screen}}^{ P-e}$, (c) charge and charge $E_{\mathrm{screen}}^{Q-Q}$, (d) charge and test electrons $E_{\mathrm{screen}}^{Q-e}$, and an ionization energy $E_{\mathrm{screen}}^{\Omega}$. Here, each value of $E_{\mathrm{screen}}(\vec{r}_{i}, \vec{r}_{j})$ is colored on the edge connecting $\vec{r_{i}}$ and $\vec{r}_{j}$, where the pair $\left( i, j \right)$ denotes the lattice sites of the two fixed test electrons.}

    \label{fig:screening}
    \end{figure*}

\section{Calculation and analysis of Screened Interaction}  
In the main text, we calculate the screening energy self-consistently using the semiclassical electrostatic potential. Let us delve into the detailed parameters and numerical reference values of this method we've used in this section. Summarizing the method briefly, the method aims to calculate the screening energy from the difference of bond polarization energy for configurations with zero, one, or two fixed test electrons. The response of the system in the presence of fixed test electrons is represented by the microscopic quantities $Q_{i}$ and $\vec{P}_{i}$, being optimized by self-consistently converging the Hamiltonian $H_{v} = -t_{v} \sum_{\langle i, j \rangle}\left( v_{i}^{\dagger}v_{j} +h.c.\right)+ \sum_{i=1}^{N} \epsilon_{i} v_{i}^{\dagger}v_{i}$, where $t_{v}=3.0 \mathrm{eV}$ denotes the hopping constant of valence electrons $v^{\dagger}_{i}$. 

Evaluating the screening energy for a given interacting bond requires four polarization energies—$E_{\mathrm{pol}}^{e_{1}, e_{2}}$, $E_{\mathrm{pol}}^{e_{1}}$, $E_{\mathrm{pol}}^{e_{2}}$, and $E_{\mathrm{pol}}^{0}$—corresponding to the two, one, and zero test electron configurations (see Eqs.~\eqref{eq:Epol} and \eqref{eq:screen}). To initialize the self-consistency loop for the background configuration ($E_{\mathrm{pol}}^{0}$), we start from a charge-neutral ($Q_{i}=0$, $\rho_{i}=1$) and unpolarized ($\vec{P}_{i}=\vec{0}$) state. The resulting converged background distributions, $Q_{i}^{(0)}$ and $\vec{P}_{i}^{(0)}$, are then used as the initial guess to converge the one and two test electron configurations ($E_{\mathrm{pol}}^{e_{1}}$, $E_{\mathrm{pol}}^{e_{2}}$ and $E_{\mathrm{pol}}^{e_{1}, e_{2}}$). Moreover, we introduce a spatial cutoff in the self-consistent calculation to ensure stable numerical convergence. Specifically, when evaluating the response to test charges placed at sites $I$ and $J$, only the redistributed charges $Q_{i}$ and induced dipoles $\vec{P}_{i}$ within a radius of $10a$ from the midpoint $(\vec{r}_{I} + \vec{r}_{J})/2$ are allowed to relax, while all sites outside this region are held fixed at their unperturbed initial values. This truncation is well justified because the polarization response is predominantly localized around the test charges, and the resulting active region is comparable to the full lattice radius of $25a$, ensuring that the relevant screening cloud is accurately captured.

Returning to the Hamiltonian $H_{v}$, the on-site potential term is defined as $\epsilon_{i} = -e\left( V_{Q,i} + V_{e,i} + V_{P,i} \right) + A_{i}$ where $V_{Q, i}$, $V_{e, i}$ and $V_{P, i}$ terms are the semiclassical electrostatic potentials and $A_{i}$ represents the local energy cost to add an electron. $A_{i}$ is defined as $A_i=(1-f_i)I(m_i)+f_i I(m_i+1)$. Here, $q_{i}=Q^{\mathrm{net}}_{i}=Q_{i}-n_{i}^{\mathrm{test}}$ is the dimensionless net charge, giving integer part $m_i=\lfloor q_i\rfloor$ and  fractional part $f_i=q_i-m_i$ with $0\le f_i<1$. The  function $I(m)$ corresponds to the ionization energy cost, defined as $I(m) = E_A(\vert{}m\vert{} + 1)$ for $m \le 0$ and $I(m) = -E_I(m)$ for $m > 0$, where $E_A(m)$ and $E_I(m)$ denote the $m$th electron affinity and $m$th ionization energy, respectively. 

For our model parameters, we consider an Ammann--Beenker (AB) quasicrystal with an oxygen atom on each site. Using standard atomic reference values for oxygen, we set the ionization energies to $E_I(1)=\SI{13.62}{\electronvolt}$ and $E_I(2)=\SI{35.12}{\electronvolt}$, and the electron affinities to $E_A(1)=\SI{-1.46}{\electronvolt}$ and $E_A(2)=\SI{7.71}{\electronvolt}$. Similarly, the atomic polarizability entering the induced dipole moment, $\vec{P}_{i} = \alpha ( \vec{E}_{Q,i} + \vec{E}_{e,i} + \vec{E}_{P,i} )$, is taken to be that of oxygen, $\alpha=\SI{0.802}{\angstrom^3}$.

Now, let us consider the bond polarization energy for a general system of $n$ test electrons, $E_{\mathrm{pol}}^{e_{1}, e_{2}, \dots, e_{n}}$. For convenience, we decompose it term by term as $E_{\mathrm{pol}}^{e_{1}, e_{2}, \dots, e_{n}} = E_{\mathrm{pol},\ P-Q}^{e_{1}, e_{2}, \dots, e_{n}} + E_{\mathrm{pol},\ P-e}^{e_{1}, e_{2}, \dots, e_{n}} + E_{\mathrm{pol},\ Q-Q}^{e_{1}, e_{2}, \dots, e_{n}} + E_{\mathrm{pol},\ Q-e}^{e_{1}, e_{2}, \dots, e_{n}} + E_{\mathrm{pol},\ \Omega}^{e_{1}, e_{2}, \dots, e_{n}}$, where the individual contributions are given by
\begin{align}
\label{eq:PQ}
E_{\mathrm{pol},\ P-Q}^{e_{1}, e_{2}, \dots, e_{n}} &= \sum_{i} \frac{\vec{P}_{i}}{2}\cdot \vec{E}_{Q, i} && \text{(polarization--charge)}, 
\end{align}
\begin{align}
\label{eq:Pe} 
E_{\mathrm{pol},\ P-e}^{e_{1}, e_{2}, \dots, e_{n}} &= \sum_{i} \frac{\vec{P}_{i}}{2}\cdot \vec{E}_{e, i} && \text{(polarization--test electrons)}, 
\end{align}
\begin{align}
\label{eq:QQ} 
E_{\mathrm{pol},\ Q-Q}^{e_{1}, e_{2}, \dots, e_{n}} &= -\sum_{i} Q_{i}e \frac{V_{Q, i}}{2} && \text{(charge--charge)}, 
\end{align}
\begin{align}
\label{eq:Qe}
E_{\mathrm{pol},\ Q-e}^{e_{1}, e_{2}, \dots, e_{n}} &= -\sum_{i} Q_{i}e V_{e,i} && \text{(charge--test electrons)}, 
\end{align}
\begin{align}
\label{eq:omega}
E_{\mathrm{pol},\ \Omega}^{e_{1}, e_{2}, \dots, e_{n}} &= -\sum_{i} \Omega_{i} && \text{(ionization)}.
\end{align}
Before delving into the individual contributions of these terms, let us examine how to calculate the total ionization energy $\Omega_{i}$, which represents the total energy required to ionize the neutral atom at site $i$ into an ionic state with net charge $q_{i}=Q_i- n_{i}^{\mathrm{test}}$:
\begin{align}
\Omega_i =
-\sum_{m=0}^{m_{i}} I(m+1)
\Bigl[1+\bigl(f_i
-1\bigr)\delta_{m, m_i}\Bigr] \nonumber
\\ \mathrm{if}\ m_i\geq 0
\end{align}
\begin{align}
\Omega_i =
-\sum_{m=0}^{-(m_{i}+1)} I(-m)
\Bigl[1 -f_{i}
\delta_{m,-(m_i+1)}\Bigr],\nonumber
\\ \mathrm{if}\ m_i<0.
\end{align}
The $\delta$ stands for the Kronecker delta. Note that the sign of $m_{i}$ determines whether $I(m)$ corresponds to the ionization energy or the electron affinity. Here, the summation accumulates the energy cost of each sequential ionization step up to the greatest integer $m_{i}=\lfloor q_{i}\rfloor$, while the fractional part $f_{i}$ is accounted for by linearly interpolating the final step of the ionization sequence, consistent with $A_{i}$. While in previous work on cuprates~\cite{Derriche2025Polarization} these ionization energies had an additional correction term to match electronic configuration $Q_i$ with DFT calculations or experimental observations, we refrain from making such adjustments to avoid restricting our results to a specific material.

From the term by term contributions $E_{\mathrm{pol}, \left(  *\right)}^{e_{1}, e_{2}, \dots e_{n}}$ where $(*)$ stands for each individual term in Eqs ~\eqref{eq:PQ}, \eqref{eq:Pe}, \eqref{eq:QQ}, \eqref{eq:Qe}, and \eqref{eq:omega}, we naturally determine each term in screening energy as $E_{\mathrm{screen}}^{(*)}=E_{\mathrm{pol}, (*)}^{e_{1}, e_{2}}-E_{\mathrm{pol}, (*)}^{e_{1}}-E_{\mathrm{pol}, (*)}^{e_{2}}+E_{\mathrm{pol}, (*)}^{0}$. Note that the positive sign of $E_{\mathrm{screen}}$ reduces bare Coulomb repulsion, as the effective interaction is written as $V_{ij}^{\mathrm{eff}}=\frac{ke^{2}}{r_{ij}}-E_{\mathrm{screen}}(r_{i}, r_{j})$. Fig.~\ref{fig:screening} demonstrates that the screening energy is governed primarily by valence-charge redistribution, whereas induced atomic dipoles play a minor role. Specifically, in figs.~\ref{fig:screening}(a-b), the first two dipolar terms, $E_{\mathrm{screen}}^{P-Q}$ and $E_{\mathrm{screen}}^{P-e}$, remain relatively small in magnitude. Because the dipolar field decays rapidly as $\sim r^{-3}$, its spatial range is relatively short, making the dipolar contributions sensitive to the selection of length scale $a$. In contrast, the three charge-redistribution terms—$E_{\mathrm{screen}}^{Q-Q}$, $E_{\mathrm{screen}}^{Q-e}$, and $E_{\mathrm{screen}}^{\Omega}$—reflect the high overlap of the polarization clouds when the two test electrons are adjacent and are two to three orders of magnitude larger than the dipolar contributions. The charge--test electron term $E_{\mathrm{screen}}^{Q-e}$ provides the largest positive contribution to the screening energy as illustrated in fig.~\ref{fig:screening}(c) as the induced positive background charge clouds couple with the test electrons attractively. Meanwhile the charge--charge term in fig.~\ref{fig:screening}(d) contributes negatively to $E_{\mathrm{screen}}$ representing the electrostatic repulsion penalty among redistributed charges. The local atomic-charging term $E_{\mathrm{screen}}^{\Omega}$ in fig.~\ref{fig:screening}(e) also provides a dominant contribution whose sign and magnitude depend sensitively on the local geometry and background charge distribution due to the nonlinearity of the $\Omega_{i}$. Notably, while other contributions have a tendency to follow the short-range lattice connectivity, the $E_{\mathrm{screen}}^{Q-Q}$ and $E_{\mathrm{screen}}^{\Omega}$ are the terms that construct long-range structure, yielding the inhomogeneous alternation of attractive and repulsive interaction in $V_{ij}^{\mathrm{eff}}$. This originates from the redistributed charges $Q_{i}$, which are highly sensitive to the quasiperidoic structure, and they are the only terms that represent the energy solely from the $Q_{i}$ distribution.

\section{Calculation of Spin-Singlet Superconductivity}

\begin{figure*}[htb!]
    \subfloat[]{
        \includegraphics[width=0.48\textwidth]{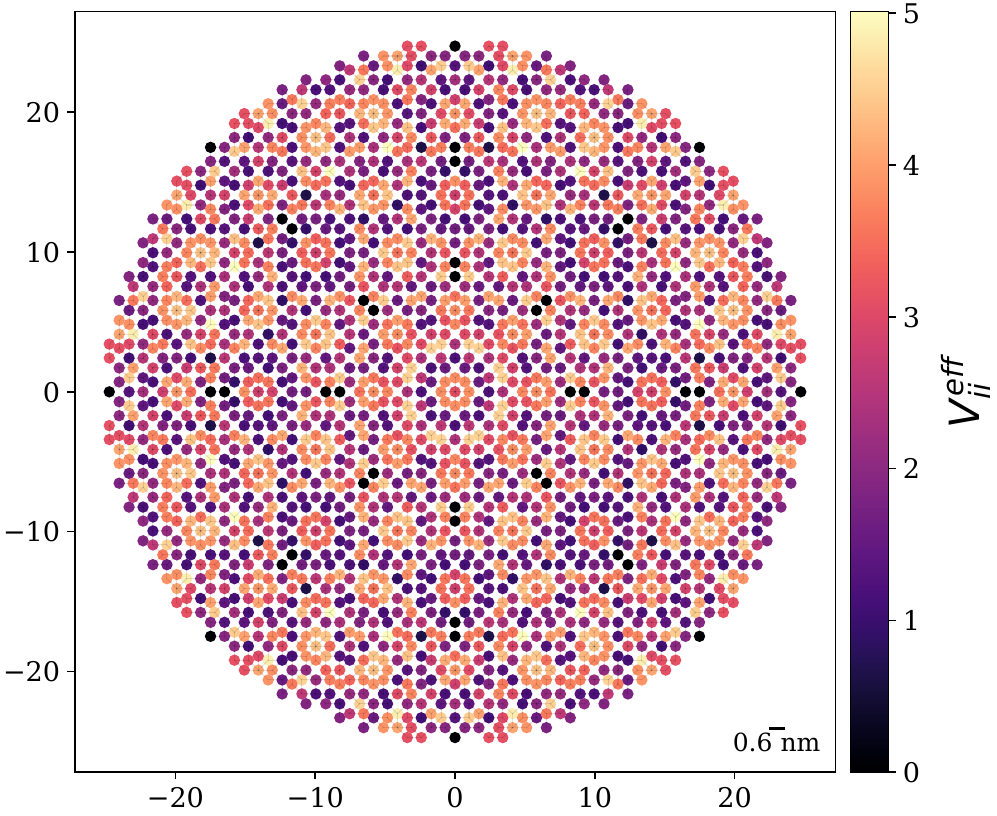}
    }
    \subfloat[]{
        \includegraphics[width=0.48\textwidth]{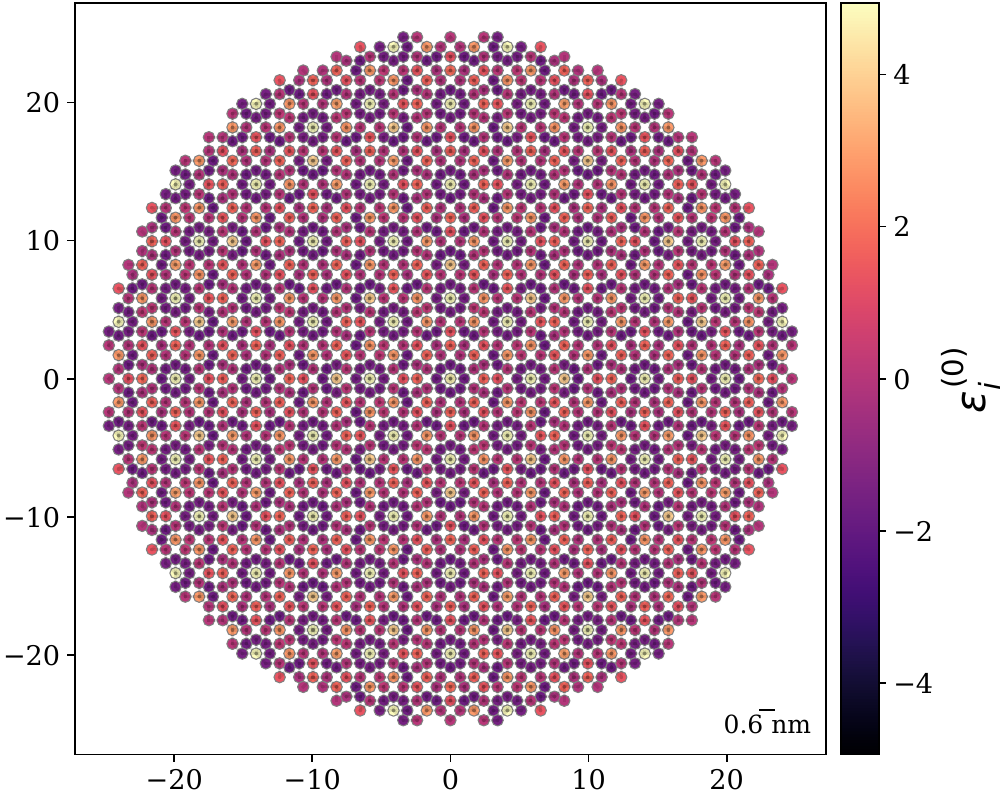}
    }
    \caption{(a) On-site interactions $V^{\mathrm{eff}}_{ii}(eV)$ and (b) unperturbed background on-site energies $\epsilon_{i}^{(0)}(eV)$ in units of $eV$ in the Ammann-Beenker quasicrystal($N=2361$, $n_v=1$, $t_{v}=3.0\text{ eV}$, and oxygen atoms at all lattice sites). A distance of 1.0 in the figure corresponds to $0.6 \text{nm}$ in real space.} 
    \label{fig:appendix}
    \end{figure*}

To construct the effective Hamiltonian for spin-singlet superconductivity, we adopt the screened parameters derived from the semiclassical polarization calculations. Specifically, the intersite interaction $V_{ij} = -V_{ij}^{\mathrm{eff}}$, on-site interaction $U_{i} = V_{ii}^{\mathrm{eff}}$, and unperturbed on-site potential $\epsilon_{i}^{(0)}$ are obtained from the preceding dielectric calculations. The intersite interaction $V_{ij}^{\mathrm{eff}}$ follows the procedure detailed in Appendix B. For the on-site interaction $V_{ii}^{\mathrm{eff}}$, we perform the same calculation with both test electrons placed on site $i$ ($n_{i}^{\mathrm{test}} = 2$), setting the bare Coulomb term to zero ($V_{ii}^{\mathrm{eff}}=-E_{\mathrm{screen}}$) to avoid self-interaction divergence because intra-atomic repulsion is already encoded in the local ionization cost $\Omega_{i}$. As illustrated in Fig.~\ref{fig:appendix}(a), $V_{ii}^{\mathrm{eff}}$ remains strictly repulsive across the lattice due to the large energy cost in $\Omega_{i}$ of placing two test electrons on a single site. To evaluate the background on-site potential $\epsilon_{i}^{(0)}$, we self-consistently converge the unperturbed charge $Q_{j}^{(0)}$ and dipole $\vec{P}_{j}^{(0)}$ distributions in the absence of test electrons within a circular cutoff of radius $10a$ centered on site $i$, and compute $\epsilon_i=-e\left(V_{Q,i}+V_{e,i}+V_{P,i}\right)+A_i$ 
in semiclassical senes as in Appendix B to set $\epsilon_{i}^{(0)}=\epsilon_{i}$. Note that this is applied only to the central site $i$. For the remaining sites, we move the center and repeat this calculation for every $N=2361$ sites. Figure~\ref{fig:appendix}(b) displays the resulting spatial distribution of $\epsilon_{i}^{(0)}$, which clearly reflects the local geometry of the quasicrystalline lattice. Note that $V_{ij}$, $U_{i}$, and $\epsilon_{i}^{(0)}$ are held fixed in the Bogoliubov--de Gennes (BdG) self-consistency equations rather than updated simultaneously with the superconducting order parameters. Although the dielectric environment could, in principle, readjust self-consistently to the configuration of superconducting carriers, we neglect this additional feedback to ensure stable numerical convergence, based on the assumption that the polarization response emains predominantly localized in its vicinity.

\section{Superfluid weight}

We calculate the superfluid weight from the static transverse linear
response of the total charge current \cite{Zhu2016BdG, Fukushima2023QC}.
Let $N$ be the number of sites and $x_{ij}=x_i-x_j$. Here, $t_{ij}$ denotes the hopping amplitude between
sites $i$ and $j$, and $\mathbf r_i=(x_i,y_i)$ is the
position of site $i$. We assume real symmetric hopping amplitudes,
$t_{ij}=t_{ji}$, with $t_{ij}=t$ for
$(i,j)\in\mathcal{B}_{\mathrm{ord}}$ and
$t_{ij}=0$ otherwise.

A weak vector potential is introduced through the Peierls
substitution,
\begin{equation}
    t_{ij}\longrightarrow
    t_{ij}\exp\left[
        -\frac{ie}{\hbar}
        \int_{\mathbf r_j}^{\mathbf r_i}
        \mathbf A\cdot d\boldsymbol{\ell}
    \right],
    \label{eq:sf_peierls}
\end{equation}
where $e>0$ is the magnitude of the electron charge,
$\hbar=h/(2\pi)$ is the reduced Planck constant, and
$\mathbf A$ is the electromagnetic vector potential.
For a slowly varying field along $x$, expanding to second
order in $A_x$ gives
\begin{equation}
    H_{\mathrm{MF}}^{\mathrm{eff}}[A_x]
    =
    H_{\mathrm{MF}}^{\mathrm{eff}}[0]
    +\frac{e}{\hbar}A_x \hat{J_x}
    +\frac{e^2}{2\hbar^2}A_x^2 {\hat K_{xx}}
    +O(A_x^3),
    \label{eq:sf_expansion}
\end{equation}
with the total paramagnetic current and diamagnetic
operators defined by
\begin{equation}
    \begin{aligned}
        \hat{J_x}
        &=
        i\sum_{ij,\sigma}
        t_{ij}x_{ij}
        c_{i\sigma}^{\dagger}c_{j\sigma},
        \\
        {\hat K_{xx}}
        &=
        \sum_{ij,\sigma}
        t_{ij}x_{ij}^{2}
        c_{i\sigma}^{\dagger}c_{j\sigma}.
    \end{aligned}
    \label{eq:sf_total_operators}
\end{equation}
The spatially averaged total charge current is therefore
\begin{equation}
    \hat{J_x}^{tot}
    =
    -\frac{1}{N}
    \frac{\partial H_{\mathrm{MF}}^{\mathrm{eff}}}
    {\partial A_x}
    =
    -\frac{e}{N\hbar} \hat{J_x}
    -\frac{e^2}{N\hbar^2}A_x {\hat K_{xx}}.
    \label{eq:sf_total_current}
\end{equation}
The paramagnetic response is described by the retarded
current correlation function
\begin{equation}
    \begin{aligned}
        \Pi_{xx}(\mathbf q,\omega)
        &=
        -\frac{i}{N\hbar}
        \int_0^\infty dt\,
        e^{i(\omega+i0^+)t}
        \\
        &\quad\times
        \left\langle
            \left[
                \hat{J_x}(\mathbf q,t),
                \hat{J_x}(-\mathbf q,0)
            \right]
        \right\rangle_{\mathrm{MF}}.
    \end{aligned}
    \label{eq:sf_kubo}
\end{equation}
Here, $\mathbf q$ and $\omega$ denote the wavevector
and angular frequency, respectively, and $0^+$ is a
positive infinitesimal specifying the retarded response.
The notation $\langle\cdots\rangle_{\mathrm{MF}}$ denotes a thermal
average in the unperturbed BdG state.
Writing $\bar K_{xx}=\langle \hat K_{xx}\rangle_\mathrm{MF}/N$, linear response
gives
\begin{equation}
    \hat{J_x}^{tot}(\mathbf q,\omega)
    =
    -\frac{e^2}{\hbar^2}
    \left[\Pi_{xx}(\mathbf q,\omega)+\bar K_{xx}\right]
    A_x(\mathbf q,\omega).
    \label{eq:sf_response}
\end{equation}
The superfluid weight is obtained from the current response in the static transverse limit. Assuming that the superconducting state preserves the rotational and reflection symmetries of the Ammann–Beenker lattice, the superfluid-weight tensor is isotropic, so it suffices to evaluate \(D_{xx}=D_s\).
\begin{equation}
    D_{xx}
    =
    \left[
        \lim_{q_y\to0}
        \Pi_{xx}(q_x=0,q_y,\omega=0)
        +\bar K_{xx}
    \right].
    \label{eq:sf_definition}
\end{equation}
Here, the static limit is taken before the transverse
long-wavelength limit. The superfluid weight is defined using
the convention that excludes a factor of $\frac{\pi e^2}{\hbar^2}$. 
We evaluate this response using the BdG eigenstates
$(u_{i\uparrow}^{n},v_{i\downarrow}^{n})^{\mathsf T}$
in the Nambu basis
$(c_{i\uparrow},c_{i\downarrow}^{\dagger})^{\mathsf T}$.
The indices $n,m$ run over all $2N$ eigenstates of this
block, including positive and negative energies.
Here, $E_n$ denotes the BdG eigenenergy of state $n$.
We define the Fermi--Dirac distribution as
$f_n=f(E_n)=[e^{\beta E_n}+1]^{-1}$,
where $\beta=1/(k_B T)$, $k_B$ is the Boltzmann
constant, and $T$ is the temperature.
The spin-summed normal correlation function is
\begin{equation}
    \rho_{ij}
    \equiv
    \sum_{\sigma}
    \left\langle
        c_{i\sigma}^{\dagger}c_{j\sigma}
    \right\rangle_\mathrm{MF}
    =
    \sum_n
        u_{i\uparrow}^{n*}u_{j\uparrow}^{n}f_n
    .
    \label{eq:sf_density_matrix}
\end{equation}
Thus,
\begin{equation}
    \bar K_{xx}
    =
    -\frac{1}{N}
    \sum_{ij}t_{ij}x_{ij}^{2}\rho_{ij}.
    \label{eq:sf_diamagnetic}
\end{equation}

We define the following matrix element:
\begin{equation}
    \begin{aligned}
        \mathcal{J}_{nm}^{x}
        &=
        \sum_{ij}t_{ij}x_{ij}
        u_{i\uparrow}^{n*}u_{j\uparrow}^{m}
        \\
        &\quad\times
        \sum_{i'j'}t_{i'j'}x_{i'j'}
        \\
        &\quad\times
        \left(
            -u_{i'\uparrow}^{m*}u_{j'\uparrow}^{n}
            +v_{i'\downarrow}^{n}v_{j'\downarrow}^{m*}
        \right).
    \end{aligned}
    \label{eq:sf_current_matrix}
\end{equation}
Evaluating the quasiparticle contractions in
Eq.~\eqref{eq:sf_kubo} gives the static kernel($\omega\rightarrow 0$)
\begin{equation}
    \begin{aligned}
        \Pi_{xx}^{\mathrm{stat}}
        &=
        \frac{1}{N}
        \sum_{n,m}
        F_{nm}\mathcal{J}_{nm}^{x},
        \\[8pt]
        F_{nm}
        &=
        \begin{cases}
            \displaystyle
            \frac{f_n-f_m}{E_n-E_m},
            & E_n\ne E_m,
            \\[7pt]
            f'(E_n),
            & E_n=E_m.
        \end{cases}
    \end{aligned}
    \label{eq:sf_static_kernel}
\end{equation}
where the static transverse limit is understood.
The derivative prescription includes both diagonal
terms and distinct degenerate eigenstates.

Combining the paramagnetic and diamagnetic contributions,
we obtain
\begin{equation}
    \boxed{
    D_{xx}
    =
    \frac{1}{N}
    \left[
        \sum_{n,m}
        F_{nm}
        \mathcal{J}_{nm}^{x}
        +
        \sum_{ij}
        t_{ij}x_{ij}^{2}\rho_{ij}
    \right].
    }
    \label{eq:sf_final}
\end{equation}
Both spin contributions are already included in
$\mathcal{J}_{nm}^{x}$ and $\rho_{ij}$, so no additional
spin-degeneracy factor is required.
The paramagnetic and diamagnetic terms are
proportional to $t^2$ and $t$, respectively.

\bibliography{polarization-QC}

\end{document}